\documentclass[aps,twocolumn,a4paper]{revtex4}
\usepackage[english]{babel}
\usepackage{graphicx}
\usepackage{gensymb}
\usepackage{float}
\usepackage{color}
\usepackage{soul}
\usepackage{amsmath}
\usepackage{placeins}
\usepackage{amssymb}
\usepackage{hyperref}

\begin{document}
\title{Disentangling geometric contributions to critical current oscillations in ring-shaped Josephson junction arrays}
\author{D.H.~Wielens}
\email{d.h.wielens@utwente.nl}
\affiliation{MESA$^+$ Institute, University of Twente, The Netherlands}
\author{S.B.~Reintsema}
\affiliation{MESA$^+$ Institute, University of Twente, The Netherlands}
\author{T.S.~Reintsema}
\affiliation{MESA$^+$ Institute, University of Twente, The Netherlands}
\author{G.~Wiersma}
\affiliation{MESA$^+$ Institute, University of Twente, The Netherlands}
\author{M.~Lankhorst}
\affiliation{MESA$^+$ Institute, University of Twente, The Netherlands}
\author{C.M.M.~Rosário}
\thanks{Present addresses: IFIMUP, Department of Physics and Astronomy, Faculty of Science, University of Porto, Portugal and International Iberian Nanotechnology Laboratory, Portugal}
\affiliation{MESA$^+$ Institute, University of Twente, The Netherlands}
\author{C.~Li}
\affiliation{MESA$^+$ Institute, University of Twente, The Netherlands}
\author{A.~Brinkman}
\affiliation{MESA$^+$ Institute, University of Twente, The Netherlands}
\date{\today}

\begin{abstract}
Ring-shaped Josephson junction arrays can be used as interferometric devices to detect fractional charges which are coupled to vortices at the interface with a topological insulator due to axion electrodynamics. In our previous work [\href{https://doi.org/10.1088/1361-6528/ac14e8}{Nanotechnology, 32, 435001 (2021)}] we demonstrated how vortices occupying the central hole of the array lead to an additional low-field modulation of the critical current as a function of the applied magnetic field. The device fabrication with topological flakes hampered the detection of many oscillation periods which are required to disentangle topological and trivial oscillations. In this work, we fabricate Josephson junction arrays of different sizes on deposited thin films of the topological insulator and thin films of gold as a reference material. We carefully investigate oscillations in different magnetic field regimes and attribute them to the different geometric areas of our samples. While the devices do not show signs of any topological signals, the results provide a framework for the analysis of complex-shaped Josephson junction array devices. 
\end{abstract}

\maketitle

\newpage
\noindent
\section{Introduction}
Josephson Junction Arrays (JJAs) have had a wide variety of applications over the past half-century. At first, multiple junctions were connected in series in a one-dimensional array, which greatly improved the accuracy of the obtained Shapiro voltage, which then was used to refine the voltage standard~\cite{Hamilton2000}. Similarly, one-dimensional arrays of junctions placed in parallel formed the basic architecture of Rapid Single Flux Quantum logic \cite{Semenov}. Then, ladder-like JJAs were used as platforms for studying non-linear wave phenomena such as solitons and discrete breathers  \cite{Trias2000}. Afterwards, studies moved to two-dimensional arrays that served as a platform for quantum phase transitions~\cite{Fazio2001} and vortex and/or Mott physics~\cite{Poccia2015, Lankhorst2018, Pei2022, Bottcher2023}. Here, the vortices in the array form a controllable analogy to electrons in a solid.  More recently, the use of JJAs has shifted from model systems towards quantum hardware, where JJAs can either be used directly as quantum circuits, such as for braiding operations~\cite{Lankhorst2021, Myoren2024}, or where they are used as auxiliary hardware for RF signal generation~\cite{Vervoort2025}, and for parametric amplification~\cite{Castellanos2007, Macklin2015}.

In this work, we focus on interferometry experiments with vortices. Such experiments were firstly introduced for Corbino-disk geometries where vortices can interfere due to the Aharonov-Casher effect~\cite{Wees1990}. Afterwards, the framework of axion electrodynamics was employed to show how Josephson vortices can bind a fractional charge of $e/4$ when the weak link of the JJA is a topological insulator~\cite{Nogueira2016, Wit2026}. By using a ring-shaped JJA these fractional charges can then interfere around the central hole, which leads to an oscillation period of $4\Phi_0$ compared to the standard $\Phi_0$ period for normal charge carriers~\cite{Nogueira2018}.  

In our previous work~\cite{Brevoord2021} we set out to perform these axion electrodynamics experiments, for which we fabricated JJA devices on the topological insulator BiSbTeSe$_2$ (BSTS) and on a reference (non-topological) material, in this case Au. However, the device fabrication required the exfoliation of BSTS flakes, which limited and confined the JJA geometry to the shape and size of the obtained flake. As we realized that the device geometry plays an important role in the obtained electronic transport data, in this work we set out to study a more controlled set of devices fabricated on thin films of topological and reference devices. To this end, we study the modulation of the critical current by an external magnetic field of these devices and disentangle the different components observed in the resulting $I_\text{c}(B)$ patterns. The present work hereby forms a benchmark for future studies on topological effects in ring-shaped Josephson junction arrays.

\section{Device geometry and fabrication}
\begin{figure*}[t!]
	\includegraphics[width=\textwidth]{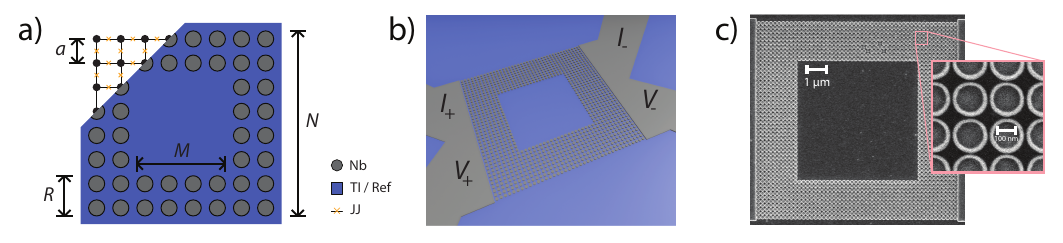}
	\caption{\textbf{Device geometry}. \textbf{(a)} Schematic overview of the Josephson Junction Array with a hole in the middle. The array consists of $N\times N$ superconducting (Nb) islands which are spaced apart by the lattice constant $a$. The hole is created by removing the middle $M\times M$ islands. The device can also be represented by the hole size and the amount of rings $R$ of islands that surround it. The array of islands is placed on top of a topological insulator (TI) or on top of reference material (Au). The Josephson junctions reside in between the islands and are depicted in the top-left corner by the orange crosses. \textbf{(b)} 3D render of the device layout for an array with $N=40$, $M=20$. The current leads (extending to bond pads outside of the figure) are shown as well. The labels denote the electrical connections during measurements. \textbf{(c)} SEM picture of a representative array, where the array and its islands are clearly seen. The inset shows a zoom of part of the array. The islands in this photo have a radius of 75~nm and the separation distance is 50~nm.}
	\label{fig1}
\end{figure*}
We fabricated a range of devices with different array sizes on different thin films. All devices shown here are fabricated on Al$_2$O$_3$ substrates. Firstly, a thin film is deposited on the sample. Here, two materials are used throughout the study. Either a 10~nm thin film of the topological insulator (TI) (Bi$_{1-x}$Sb$_x$)$_2$Te$_3$~(BST) is deposited by means of molecular beam epitaxy~(MBE) (for details on the deposition and material properties, see Ref.~\cite{Mulder2022}), or gold ($\sim$110~nm) is deposited by means of sputter deposition. After the deposition of the thin film we use e-beam lithography to define the array and its leads and subsequently sputter deposit 60~nm of Nb with a 2~nm capping layer of Pd. The arrays used vary in size, for which the relevant parameters are outlined in Fig.~\ref{fig1}(a). An array consists of $N\times N$ superconducting islands. The hole in the array is created by not patterning the $M\times M$ islands in the middle of the array. The islands form a square lattice with lattice constant $a$. The square area spanned by four junctions is called a plaquette. While one can talk about an array with a hole, a different viewpoint considers the device to consist out of $R$ concentric `rings' of islands, where the innermost ring contains $M+2$ islands along its side and the outermost ring contains $N$ islands. In Fig.~\ref{fig1}(b) we show a render of the device where also the current leads (extending to four bond pads outside of the image) are visible. The geometry of the current leads is important for the calculation of flux focusing effects. The text labels denote how the electrical connections are made during the electronic transport measurements. In Fig.~\ref{fig1}(c) we show an SEM image of one of the devices, where the superconducting islands can be seen. The walls of the islands appear lighter on the image as these are in reality also higher due to the lift-off fabrication process. 

\section{Simulations of ring-shaped arrays}
\begin{figure*}[t!]
	\centering
	\includegraphics[width=\textwidth]{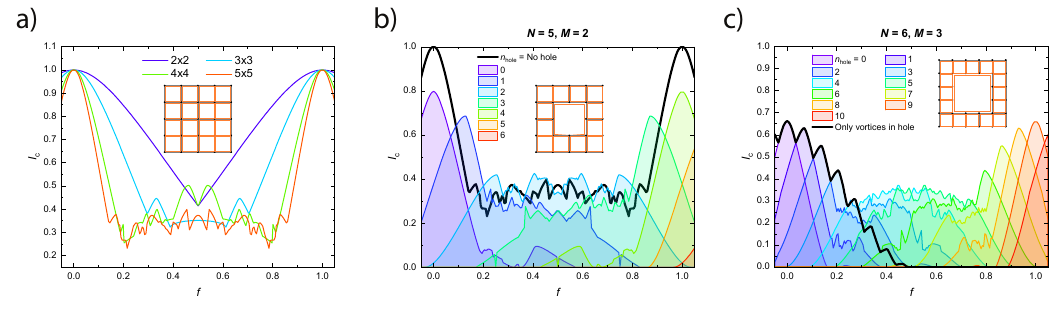}
	\caption{\textbf{Simulations for square arrays with and without a hole.} \textbf{(a)}~Modulation of the critical current of square arrays as a function of the external magnetic flux. For each value of the magnetic flux the maximum current is computed for which each vortex configuration is stable. Then, the maximum of all those current values is computed and shown here. Inset: schematic overview of a 5$\times$5 array, where there are $N=5$ superconducting islands (black dots) in both horizontal and vertical direction and there are $(N-1)^2$ plaquettes (orange boxes). \textbf{(b)} Simulations for an $N =5$, $M=2$ array. Each colored region represents solutions for all possible vortex configurations in which all plaquettes have either 0 or 1 vortex and for which amount of vortices in the hole is indicated by the legend. Additionally, the $I_c(f)$ curve for a square $5\times5$ array without a hole is shown. The inset shows a schematic overview of the device. \textbf{(c)} Simulations for an $N=6$, $M=3$ array. Here, the black overlay represents the simulations for which we only add vortices to the hole but keep all plaquettes forced at 0 vortices.}
	\label{fig2}
\end{figure*}
Before we discuss the measurement setup and experimental results we firstly introduce numerical simulations on arrays with similar geometries. The simulations are performed using the pyJJAsim package~\cite{pyjjasim} which solves the resistively and capacatively shunted Josephson junction (RCSJ) model for two-dimensional arrays (see Sec.~A of Suppl. Mat.~\cite{SI}).

It is instructive to start with simulations of devices that do not contain a hole. We simulate the critical current $I_c$ as a function of the applied magnetic flux (normalized to the flux quantum) $f=\Phi_{\text{ext}}/\Phi_0$ for square arrays of size 2$\times$2, 3$\times$3, 4$\times$4 and 5$\times5$. The numerical code allows us to compute the maximum current for which the array is stable (i.e. vortices are not moving and hence the device is fully superconducting) for a given external magnetic flux and a given vortex configuration. This vortex configuration is an array of integer values, where each value represents the amount of vortices present in a given plaquette. For a square array with $N$ islands in each direction, the number of plaquettes is $(N-1)^2$. \\ 
If we simulate for an external flux $f\in[0, 1]$, each plaquette can either contain 0 or 1 vortex \footnote{
While there is no fundamental limit on the amount of vortices that can be present in each plaquette within the external field range of $f\in[0,1]$, in practice the most stable situations arise from vortex configurations that only contain 0 or 1 vortices in each plaquette. The basic argumentation is that a vortex lattice will always try to redistribute itself into a situation that minimizes the energy, and if multiple vortices are present within one plaquette the rest of the array will have to redistribute itself for it, which makes the vortex configuration have a defect at the place where multiple vortices resides. This will always come at a cost, and as such the $I_{\text{c}}$ for such case will in general always be lower. This situation can change if the array itself is rather inhomogeneous, i.e. when the individual junctions within the array have a substantial spread in the values of their $I_{\text{c}}$. In our simulations, we treat the array as a homogeneous object where all junctions are identical.}, and thus we can represent the vortex configuration as a binary number whose length (number of digits) is the number of plaquettes. We can simulate over all vortex configurations by performing binary counting from 0 to $2^{(N-1)^2}$. In physical measurements, we only see the transition from a superconducting state to a dynamic (flux flow / voltage) state and hence we are not interested in the stability of each individual vortex configuration. Instead, for each value of $f$ we find the vortex configuration that results in the largest critical current, and it is that value of $I_c$ that we then plot in an $I_c(f)$ graph. The results for 2$\times$2 to 5$\times$5 arrays are shown in Fig.~\ref{fig2}(a). All simulations (unless otherwise noted) are done for a screening parameter $\beta_{\text{L}}\equiv2\pi L I_{\text{c}}/\Phi_0=0$, where $L$ is the inductance. \\
The 2$\times$2 data looks like a SQUID, but as the device here is a four-junction device the modulation depth is different than one would expect for a true SQUID without screening. For larger arrays, we note that the central lobe decays more rapidly and other peaks start to appear. These peaks are the onsets of the well-studied resonance features associated with minimum ground state energy configurations where the frustration is a fractional number $f=p/q$. This can be more clearly observed in large arrays~\cite{Poccia2015, Vervoort2025, Tinkham1983, Teitel1983, Panghotra2020, Bottcher2023}. 

In this work, we are interested in how a hole in the middle of the array changes the observed $I_c(f)$ patterns. The hole has a larger area, $(a\cdot M)^2$ compared to $a^2$ for a plaquette. Hence, if for $f=1$ all plaquettes would contain 1 vortex, the hole would contain $M^2$ vortices. For the simulations, this means that we need to compute all vortex configurations (the binary counting) for putting $0, 1, 2,\ldots, M^2$ vortices in the hole. \\
In Fig.~\ref{fig2}(b) we show the results for a $5\times5$ array with a $2\times2$ hole and in Fig.~\ref{fig2}(c) we show the results for a slightly larger array. Each colored region represents the solution of all vortex configurations, where the hole has a fixed number of vortices as presented in the legend. As expected from our previous work~\cite{Brevoord2021}, the vortices in the hole lead to additional oscillations (i.e. $n_{\text{hole}}=1$ peaks at $f\approx0.13$). We note that the curves of $n_{\text{hole}}=i$ and $n_{\text{hole}}=M^2-i$ are the same, when mirrored around $f=0.5$ and when $i\in\mathbb{N}<M^2/2$, something that was also observed before for arrays without a hole~\cite{PhDLankhorst2022}. If $M$ is even, then the solution for $n_{\text{hole}}=M$ itself is symmetric around $f=0.5$. In panel~(b), we have created a hole of $M=2$. As we inject current from left to right through the array, in the middle columns of islands we now miss a single row of islands. Therefore (neglecting the fact that current redistributes along the first two columns of islands before reaching the rim around the hole) we expect the critical current of the array for $f=0$ to drop by $\frac{5\text{ rows }-\text{ }1\text{ row}}{5\text{ rows}}=\frac{4}{5}$. \\
The same holds for panel~(c) where we have $\frac{6\text{ rows }-\text{ }2\text{ row}}{6\text{ rows}}=\frac{2}{3}$. In the same panel, we furthermore show the simulation results for only vortices in the hole. Here, we keep the rest of the plaquettes fixed at zero vortices. This is in line with the simulations that were also presented in our earlier work~\cite{Brevoord2021}. We observe a crossover where it becomes more favorable to not only have vortices in the hole, but also in the rest of the array. This crossover is important as it marks the transition where the critical current of the array no longer has a predictable oscillation period but rather turns into an aperiodic signal. The consequence of it is that there is an upper bound on the amount of oscillations that one can observe in this exemplary ring-shaped array; the black curve shows that one might expect to measure 8~oscillations over $f\in[0,1/2]$ while due to vortices entering different plaquettes this number is practically reduced to 4. While we would like to study this crossover in more detail, the unfortunate scaling of the amount of vortex configurations limits the array size that can be studied numerically when considering all vortex configurations \footnote{The simulation for the $N=6$, $M=3$ array required several days of computation time on an 64C/128T node.}, and hence we can not simulate the larger arrays that are studied experimentally. 
On the other hand, when we numerically studied the oscillation period of our arrays by only considering vortices inside of the hole and not anywhere else in the array (black line of Fig.~\ref{fig2}(c)), we noted that the oscillation period only scales with the inverse area of the hole, $\Delta f\sim M^{-2}$, when the array is sufficiently large (for our experiments, $M\gtrapprox10$, see Sec.~B of the Suppl. Mat.~\cite{SI}). This puts a lower limit on the size that arrays should have if we want to understand all oscillatory features in detail.

\section{Measurement setup}
\begin{figure*}[t]
	\centering
	\includegraphics[width=\textwidth]{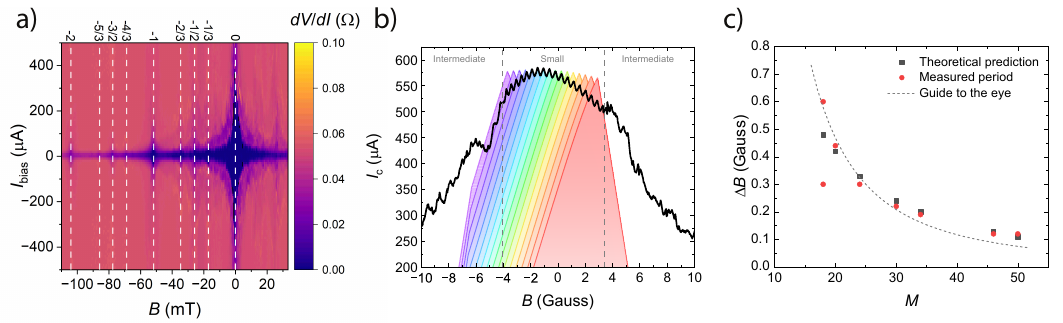}
	\caption{\textbf{Different regimes of magnetic field scans}. \textbf{(a)} Differential resistance map of a superconducting array with $N=40$, $M=20$ on top of a thin film of gold. The critical current shows peaks corresponding to fractional filling factors (labels on top axis). Data was acquired with lock-in techniques. \textbf{(b)} The critical current extracted from a detailed $V(I,B)$ map. In addition simulation results are plotted for an array with the same size. The simulation data has been rescaled for improved visibility. \textbf{(c)} Extracted periodicity of the low-field oscillations for devices with various hole sizes. The number of rings remains constant, i.e. $N=2R+M$ with $R=10$. While the theoretical prediction takes into account the effective $A_{\text{tot}}$, the dashed guide to the eye is a simple curve of the type $a/M^2$ that does not take the explicit effective areas and flux focusing effects into account.}
	\label{fig3}
\end{figure*}
We now turn our attention to the experimental results. All electronic transport measurements were performed in an Oxford Instruments Triton 200 dilution refrigerator. For TI-based devices the measurements were performed at base temperature (typically 30~mK) and for Au-based devices the measurements were performed at elevated temperatures (0.5 - 1~K) to reduce the critical current of the devices to tolerable current bias limits based on the available cooling power and heating of the RC-filters on the mixing chamber stage. Measurements were either performed through conventional lock-in measurement techniques to measure the differential resistance as a function of an externally applied dc bias current, or measurements were performed by means of a waveform generator and an oscilloscope. The waveform generator (Agilent 33220A) is configured to generate a sawtooth voltage waveform at a low frequency (typically 17~Hz) which then is converted into current by an opto-isolated source module (QuTech IVVI) that is connected to the device. The voltage across the device is amplified and opto-isolated (QuTech IVVI) and subsequently measured with a digitizer card (NI PCI-5992) in a National Instruments PXI rack. By measuring a full period of the waveform we acquire IV-curve measurements in both (up and down) sweep directions. We repeat the measurements to improve the signal-to-noise ratio by averaging the acquired curves, and we perform such measurements for each value of an applied magnetic field. As our standard magnet power supply (Oxford Instruments IPS 120-10) does not have the required resolution for such measurements, we use a Keithley 2400 SMU to supply the magnet current. A schematic overview of the measurement setup and acquired signals is shown in Sec.~C of the Suppl. Mat~\cite{SI}.

\section{Low- and high-field oscillations}
\begin{figure*}[t]
	\centering
	\includegraphics[width=\textwidth]{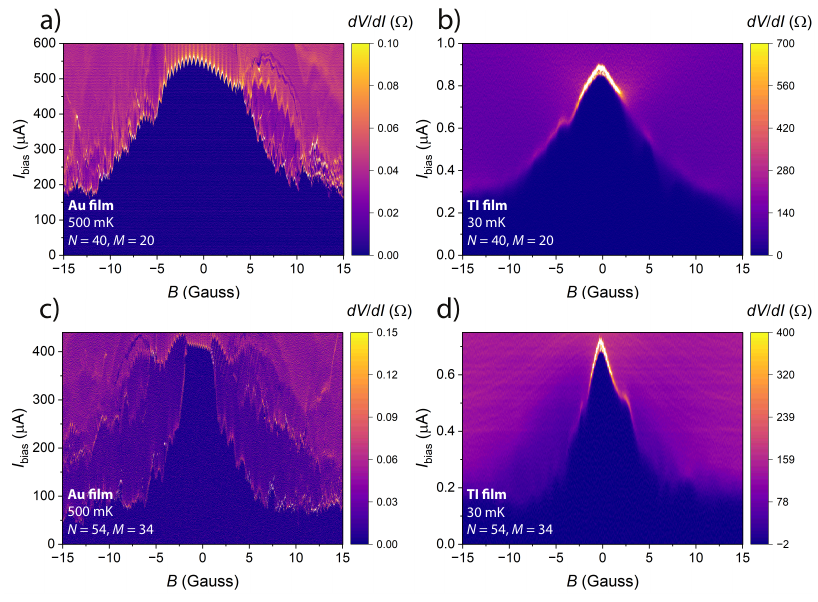}
	\caption{\textbf{Intermediate field regime}. The four panels show the differential resistance of each device, as obtained by numerical differentiation of the $V(I,B)$ maps taken with the PXI rack. \textbf{(a)} Data for an Au device with array parameters $N=40, M=20$, measured at 500~mK. \textbf{(b)} Data for a TI device with the same geometry as (a), measured at 30~mK. \textbf{(c)} Data for an Au device with array parameters $N=54, M=34$, measured at 500~mK. \textbf{(d)} Data for a TI device with the same geometry as (c), measured at 30~mK.}
	\label{fig4}
\end{figure*}
While we measured many different devices on either a TI or Au thin film, we choose to focus on a single device first and discuss the main features that we see, as these are representative for all of the devices that were measured. We focus on the field modulation in the mT~range as shown in Fig.~\ref{fig3}(a). Here, we show the differential resistance of an $N=40$, $M=20$ array of Nb islands on an Au thin film, measured at 500~mK. The critical current decreases as a function of the applied magnetic field, but shows peaks where the filling factor $f=B/B_0$ fulfills the aforementioned condition of being a fractional number $f=p/q$. Here $B_0=\Phi_0/a^2$, which for this device with $a=200$~nm means that $f=1$ occurs at $B=51.7$~mT. We show that despite the small size of our array compared to typical arrays for which this frustration is studied~\cite{Poccia2015, Vervoort2025, Panghotra2020, Bottcher2023, Sasmal2025} and despite the fact that our small array contains a hole, we still observe the plaquette-related physics with a very good agreement between the measured and predicted value of $B_0$. \\ 
Next, we zoom in on the peak around zero magnetic field. To obtain sufficiently high resolution data in both magnetic field and in current, we now use the oscilloscope-IV technique. From the acquired dataset (similar map as in panel (a)), we extract the critical current which we then plot in Fig.~\ref{fig3}(b). We distinguish two regimes: the low- and intermediate-field regime (with the high-field regime of Fig.~\ref{fig3}(a) completing the picture). \\
Let us first focus on the low-field regime. We performed RCSJ simulations for the exact device geometry and show that the periodicity observed in the low-field regime can be explained from vortices entering the central hole of the device. Here, we present the simulation results as the colored regions in the figure. Each peak indicates the region (in current and field) for which a particular amount of vortices can reside in the hole while the rest of the array does not contain any vortices, similar to the black envelope line in Fig~\ref{fig2}(c). We had to rescale the x-axis for the simulations to have a good overlap with the experimental data and hence observe that the periodicity of the oscillations, $\Delta B=0.44$~Gauss, does not scale with $A_{\text{hole}}\equiv(M\cdot a)^2$, which for this device would result in $\Delta B=1.29$~Gauss. Instead, we find that the area follows a scaling where $A_{\text{tot}}=A_{\text{ff}}+A_{\text{eff}}$. The first term denotes flux focusing effects that push the magnetic field from the big current leads into the array, and the second term denotes the effective area of the hole. This effective area can be described by treating the array as a set of concentric rings, where each of these rings contributes to the oscillations. The calculation for the flux focusing area and the derivation for the effective ring size can be found in Sec.~D and E of the Suppl. Mat.~\cite{SI}, where for the latter we show that 
\begin{equation}
    N_{\text{eff}}=\left[\frac{1}{R}\left(\frac{1}{N_1^2} + \frac{1}{N_2^2} + \cdots + \frac{1}{N_R^2}\right)\right]^{-1/2}
    \label{eq:Aeff}
\end{equation}
Here, $R$ is the number of concentric rings and $N_1$ through $N_R$ are the side length of each of these rings. The effective area $A_{\text{eff}}$ is then simply computed as $A_{\text{eff}}=(N_{\text{eff}}\cdot a)^2$. For the shown device with $M=20$ we find that the effective hole size is not 20, but rather 29.63. Finally, by using $A_{\text{tot}}$, in which we also take the flux focusing into account, we find a good correspondence between the experimental and theoretical oscillation periods, where for the latter we find 0.42~Gauss. \\
As multiple devices were fabricated we repeat the analysis of the oscillation period for each of the devices. In our devices, we kept the number of rings constant ($R=10$) such that $N=2R+M$. In Fig.~\ref{fig3}(c) we plot the extracted oscillation period for each device. The extracted $I_{\text{c}}(B)$ curves for the data points are shown in Sec.~G of the Suppl. Mat.~\cite{SI}. We also show the expected oscillation period, taking into account the effective hole size and flux focusing effects. The dashed line, a guide to the eye, is a simple fit of $\Delta B=a/M^2$ which incorporates the effective area of Eqn.~\ref{eq:Aeff} and the flux focusing effects as a constant within the prefactor $a$. The extracted experimental oscillation period matches well with the theoretically predicted period for all devices except for the outlier at $\{M=18,\text{ }\Delta B=0.3$~Gauss$\}$, which is a severely disordered device where the fabrication was not optimal (SEM images for all devices are shown in Sec.~F of the Suppl. Mat.\cite{SI}, here we specifically mention the device of panel (b)).

\section{Intermediate-field oscillations}
Finally, we turn our attention to the oscillations in the intermediate-field regime. Within the framework of our previous work and the theoretical framework of axion electrodynamics, one would like to resolve a sufficient number of oscillations to disentangle possible topological contributions. To this end, we must also understand the seemingly aperiodic structure of $I_\text{c}(B)$ outside of the low-field oscillations. \\
In Fig.~\ref{fig4} we show the numerically computed differential resistance maps of four different devices. Two devices are fabricated on a Au thin film and are measured at 500~mK and the other two devices are fabricated on a BST thin film and are measured at the base temperature of the setup. While for the analysis of oscillations one might directly extract the $I_{\text{c}}(B)$ from the voltage maps, the differential resistance maps show that some devices have a lot of additional features outside the fully superconducting regime while other devices do not exhibit such features. The selection of devices shown here may suggest that the additional features are limited to Au devices only, but we show in Sec.~H of the Suppl. Mat.~\cite{SI} that TI devices can also exhibit it, albeit only for one heavily disordered device where the columns of islands next to the current leads did not lift-off successfully and thus may be (partially) merged. We will now describe the variety of features we observe in the data. \\

For all devices, the critical current has a strong maximum near zero magnetic field. The critical current remains high (and oscillatory) as long as vortices only enter the central hole, leaving the rest of the plaquettes empty. This is in line with our reasoning and simulation results concerning the observations in Fig.~\ref{fig2}(c). Once vortices enter the array itself the periodicity is lost and the critical current lowers to a slowly decreasing background value. The plaquette physics shown in Fig.~\ref{fig3}(a) would suggest that the maximum near zero field should be a peak-shaped feature, but we observe both peaks and plateaus in different devices. 
The plateau can arise when arrays have a large screening parameter $\beta_L$. In that case, their overall envelope of the low-field oscillations becomes much more flat (Sec.~J and K of Suppl. Mat.~\cite{SI}). Such a plateau should be able to extend for many more oscillations and furthermore one of the additional TI devices also showed a plateau while for that material $\beta_L\ll1$ (estimations of $\beta_L$ in Sec.~I of Suppl. Mat.~\cite{SI}).
On the other hand, the arrays can exhibit different types of weak spots; these can either be purely geometry-induced, such as an inhomogeneous current density distribution due to the presence of the hole, where the corners of the hole will carry the largest current, or these weak spots can be due to imperfections such as island-to-island size variations, missing islands, merging of islands or lift-off imperfections. Such weak spots in the array can allow vortices to enter specific plaquettes earlier, leaving part of the array still in a superconducting state. The resulting measured differential resistance is then no longer zero, but it is also not as large as the fully dissipative state where there is vortex flow in the entire array. 
We see multiple striking features within this partially superconducting state. Firstly, we notice that the next switching current even increased with respect to the plateau's critical current. We suspect that redistribution of the funneled current along the arms around the hole might relieve the junctions closest to the hole's edge a bit. Secondly, we also observe oscillations in this regime, but they have a slightly larger oscillation period. This period does not match any particular area within the device. However, it does get closer to the actual area of the hole (instead of the effective area). We therefore think that within this regime, there are rings of the array that no longer contribute to the effective area. An exemplary scenario would be that the columns of islands closest to the current leads have the strongest flux focusing and thus enhance the local magnetic flux passing through those plaquettes the most.

We finally note that a plateau-like feature has been observed before in one-dimensional arrays of MgB$_2$, where the authors reasoned that substantial screening can lead to this observation~\cite{Kasaei2019}. If we consider the Au devices with their significant $\beta_L$ value this can a plausible explanation for our plateau as well.However, we should note that the observation of a plateau in one of the TI devices does not fit in this reasoning, unless the heavy disorder is the cause of the plateau in that specific case. Simulations in which the Meissner screening due to the current leads can be combined with the RCSJ physics of the junction array itself might give more insight into the mechanism responsible for this plateau.

\section{Conclusions}
In this work we have studied ring-shaped Josephson junction arrays through numerical simulations and electronic transport measurements. First, we have shown through simulations of devices with and without a central hole how the critical current of such arrays is modulated. We observe a crossover between oscillations due to the central hole to situations where plaquettes outside the hole also get populated with Josephson vortices. \\
Then, we turned to the transport measurements on a variety of array sizes. We categorized our magnetic field scans in three different regimes. Firstly, for the high magnetic field range we observe modulations in the critical current due to the plaquette physics typically observed for arrays without a hole. This physics remains unchanged for our devices. Secondly, for the low magnetic field range we observe the oscillations that we studied in our numerical simulations. We find that the oscillation period does not directly scale with the hole size, but it rather requires the concept of an effective hole size in combination with the standard flux focusing. Lastly, in the intermediate field regime we showed how the appearance of vortices in the plaquettes leads to 
multiple switching transitions of segments of the array before all plaquettes are dissipative. These features seem most prominent when either the inductance parameter is large or when an array is heavily disordered. The vortices that enter plaquettes hamper the detection of periodic signals with a period much larger compared to the conventional oscillations due to vortices in the hole, and therefore our analysis focuses on geometrical effects, such as the hole size, flux focusing and the coexistence of hole-induced oscillations with plaquette physics, instead of topological effects. These findings are crucial to understand the applicability of ring-shaped Josephson junction arrays in interferometric applications such as the detection of fractional charges at the surface of topological insulator devices. 

\section*{ACKNOWLEDGEMENTS}
The authors thank İnanç Adagideli and Stijn de Wit for fruitful discussions.

\end{document}


\title{Supplementary Material to: Disentangling geometric contributions to critical current oscillations in ring-shaped Josephson junction arrays}
\author{D.H.~Wielens}
\affiliation{MESA$^+$ Institute, University of Twente, The Netherlands}
\author{S.B.~Reintsema}
\affiliation{MESA$^+$ Institute, University of Twente, The Netherlands}
\author{T.S.~Reintsema}
\affiliation{MESA$^+$ Institute, University of Twente, The Netherlands}
\author{G.~Wiersma}
\affiliation{MESA$^+$ Institute, University of Twente, The Netherlands}
\author{M.~Lankhorst}
\affiliation{MESA$^+$ Institute, University of Twente, The Netherlands}
\author{C.M.M.~Rosário}
\thanks{Present addresses: IFIMUP, Department of Physics and Astronomy, Faculty of Science, University of Porto, Portugal and International Iberian Nanotechnology Laboratory, Portugal}
\affiliation{MESA$^+$ Institute, University of Twente, The Netherlands}
\author{C.~Li}
\affiliation{MESA$^+$ Institute, University of Twente, The Netherlands}
\author{A.~Brinkman}
\affiliation{MESA$^+$ Institute, University of Twente, The Netherlands}

\maketitle

\begingroup
\let\clearpage\relax        
\linespread{1}\selectfont   
\setlength{\parskip}{0pt}   
\renewcommand{\tocname}{\texorpdfstring{\hfill Contents\hfill\mbox{}}{Contents}}  
\tableofcontents
\endgroup

\clearpage
\appendix

\section{Simulation software}
\label{SI_pyJJAsim}
We make use of the package pyJJAsim that is developed by M.~Lankhorst~\cite{SI_pyjjasim}, which can be found here:  \url{https://github.com/martijnLankhorst/pyjjasim}\footnote{This version of the code uses deprecated variable types. We have updated these few instances of variable types while keeping the algorithm itself unchanged, and that version of code can be found here: \url{https://github.com/DaanWielens/pyjjasim}.}. The simulations are based on the Resistively and Capacitively Shunted Junction (RCSJ) model. In our previous work \cite{SI_ownwork} we used the same software package, but written in MATLAB. 

The array is modeled as $j$ single junctions, for which
\begin{equation}
	I_j = I_{c_j} \sin (\theta_j) + \frac{\hbar}{2e R_j}\frac{\partial \theta_j}{\partial t}+\frac{\hbar C_j}{2e}\frac{\partial ^2 \theta _j}{\partial ^2 t}
\end{equation}
\begin{equation}
	V_j = \frac{\hbar}{2e}\frac{\partial \theta_j}{\partial t}+ \sum_{j' \in J}L_{j,j'}\frac{\partial I_{j'}}{\partial t}.
	\label{eq: voltage junction}
\end{equation}
Here, $I_j$ is the current through junction $j$, $I_{c_j}$ the critical current of junction $j$, $\theta_j$ the phase difference of the junction, $R_j$ the resistance of the junction and $C_j$ represents the capacitance of junction $j$. In Eq.~\ref{eq: voltage junction}, $L_{j,j'}$ is the inductance matrix with self-inductance on the diagonal and mutual inductance off the diagonal. The dynamics of a JJA of $j$ junctions are described by the Kirchhoff's current law, Eq.~\ref{eq: Kirchhoff current}, and a Kirchhoff's law of voltage~Eq.~\ref{eq: Kirchhoff voltage}. The voltage is rewritten as gauge-invariant phase differences, where the integration constant of the time-integral does not necessary vanish,
\begin{equation}
	\sum_{\substack{n \in N \\ j \in J }} M_{n,j}I_j + I_n^{\text{ext}} = 0,
	\label{eq: Kirchhoff current}
\end{equation}
\begin{equation}
	\sum_{j \in P} A_{P,j} \theta_{j} = 2 \pi \big( z_P - \frac{\phi_P}{\phi_0}\big).
	\label{eq: Kirchhoff voltage}
\end{equation}
Here, we denote $J$ as the set of junctions in the array and $N$ as the set of superconducting islands in the array. $M_{n,j}$ describes the current law through every island, such that $M_{n,j}I_j$ describes the current through island $n$ from junction $j$. $I_n^{\text{ext}}$ represents the external bias current applied to island $n$. Eq.~\ref{eq: Kirchhoff voltage} describes the phase winding rule, as it sums over the gauge invariant phase differences along a closed path, $P$. Here, $A_{P,j}=1$, if junction $j$ is traversed by path $P$ and 0 otherwise. As a phase change of $2\pi$ to any junction does not change the physical solution, the Kirchhoff's law of current and voltage must be invariant. The Kirchhoff's law of current is $2\pi$-periodic. The phase zone, $z_P$, is introduced to make the Kirchhoff's law of voltage $2\pi$-periodic. The phase zone, $z_P$ is a set of arbitrary integers, which allows to solve another instance of $\theta_j$. Lastly, $\phi_P$ is the flux through the closed path, $P$ and $\phi_0$ is a flux quantum. Note that the topological effects are not taken into account for any of the simulations performed.

\newpage 
\section{Hole size from simulations}
\label{SI_hole}
\begin{figure}[t!]
	\centering
	\includegraphics[width=0.6\textwidth]{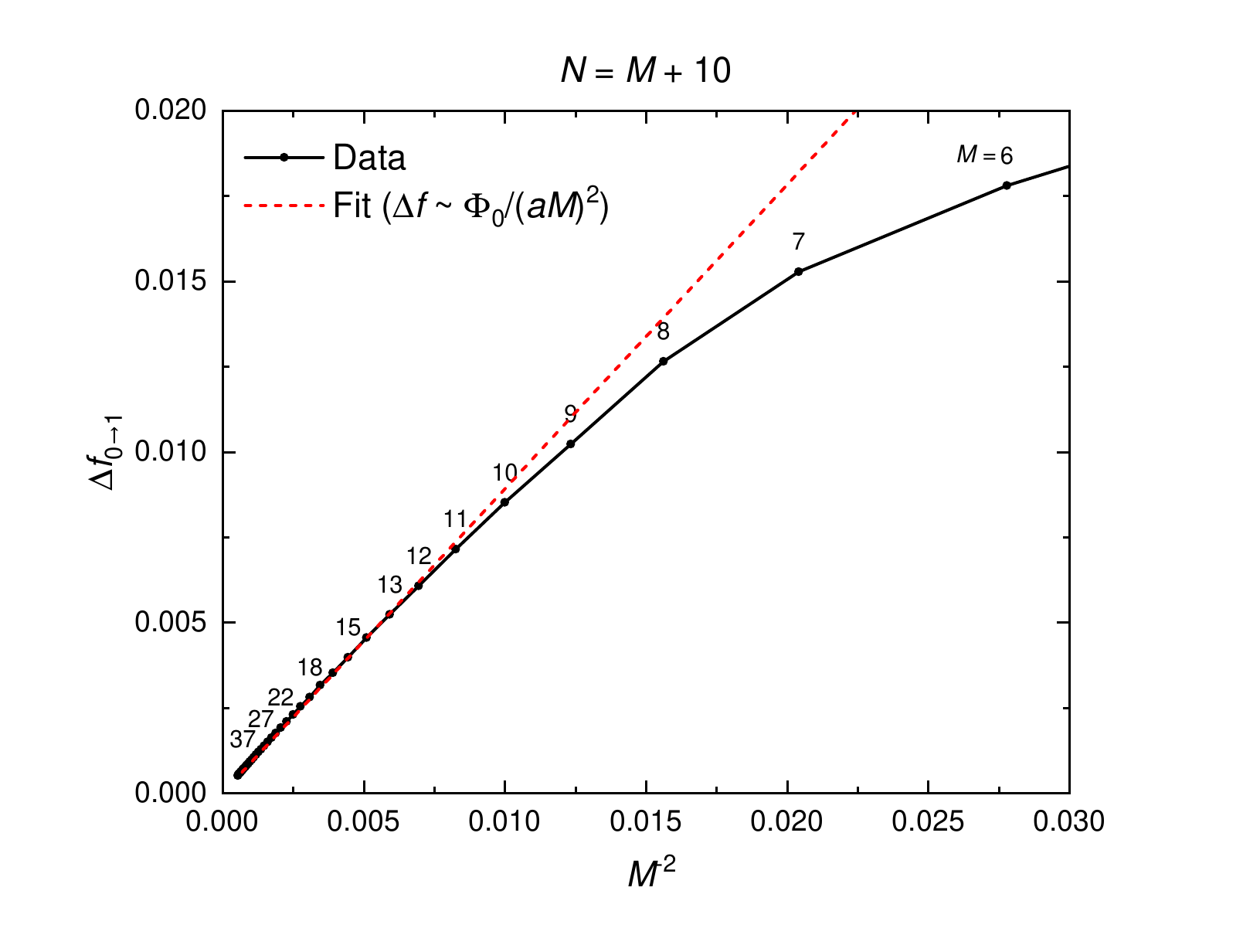}
	\caption{\textbf{Oscillation period of arrays with a hole.} The oscillation period of an array with a hole scales with the inverse of the area, given by $M^{-2}$. The oscillation period is extracted by calculating the difference between the peaks in $I_c(f)$ for $n_{\text{hole}}=0$ and $n_{\text{hole}}=1$. The data points are annotated with the values of $M$ itself. The linear fit holds well for large arrays.}
	\label{figS_oscper}
\end{figure}
From normal Josephson device physics we expect oscillations in the critical current to occur based on the area of certain features. For our device with the large central hole, we expect that since $\Phi_0=BA$, the oscillation period $\Delta B$ scales with $A_{\text{hole}}=(a\cdot M)^2$, where $a$ is the lattice constant of the superconducting islands. Since for a plaquette $f=\Phi_{\text{ext}}/\Phi_0\propto B\cdot(a^2/\Phi_0)$, we expect that the oscillation period for the hole $\Delta f_{\text{hole}}\propto M^{-2}$. In Fig.~\ref{figS_oscper} we show simulation results for arrays where we changed the hole size $M$ while keeping the array size always larger by $N=M+10$. For larger arrays ($M\gtrapprox10$) indeed the oscillation period $\Delta f$ (taken as the distance between the $n_{\text{hole}}=0$ and $n_{\text{hole}}=1$ peak) scales with $M^{-2}$.

\newpage
\section{Measurement setup}
\begin{figure}[t!]
	\centering
	\includegraphics[width=0.7\textwidth]{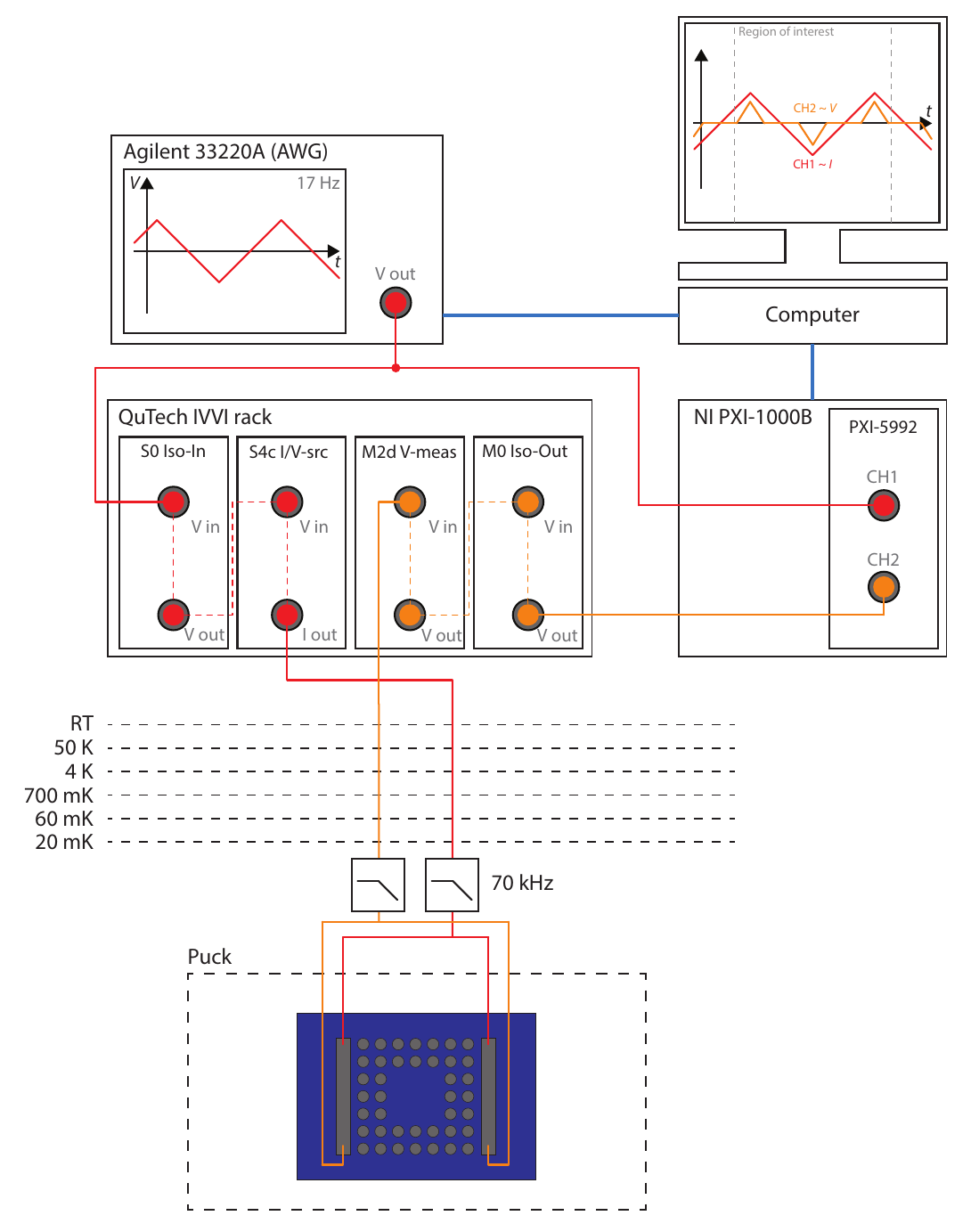}
	\caption{\textbf{Schematic overview of the measurement setup.} DC lines for current biasing the device are shown in red, lines for acquiring the voltage across the device are shown in orange.}
	\label{figS_Triton}
\end{figure}
The schematic overview shows the measurement setup. To generate a bias current through the device, an AWG is used to generate an oscillating voltage. This voltage enters the IVVI rack (which in itself is battery-powered) where firstly it is optically isolated in the S0 module. The signal is then internally routed through the IVVI modules and mainframe as indicated by the dashed lines. The applied voltage is converted into a current in the S4c module, after which it is sent to the device. Inside the fridge RC filters are installed at the mixing chamber plate. For low-Ohmic devices the cutoff frequency is $\sim$70~kHz. The voltage across the device is passing through another set of filtered lines up to the M2d voltage measurement unit, which amplify the signal 100 - 10000 times, depending on chosen settings. The amplified signal is fed to an optically-isolated port on the M0 module and is finally measured with the PXI 5922 digitizer card. The voltage from the AWG is also fed into the digitizer directly and is used to calculate the bias current. Furthermore this signal serves as a trigger (indicated by the left dashed line on the computer screen). The computer captures the region of interest for each external parameter (i.e. magnetic field).

\newpage
\section{Effective hole size}
\label{SI_eff}
\begin{figure}[t!]
	\centering
	\includegraphics[width=\textwidth]{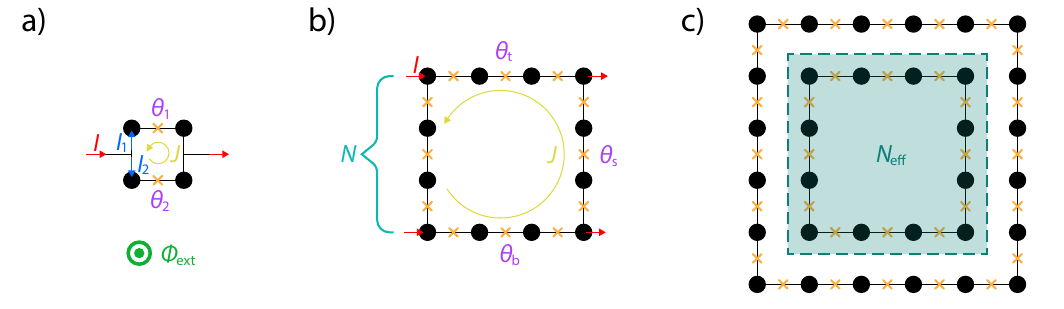}
	\caption{\textbf{Schematic overview of different Josephson junction arrays.} \textbf{(a)} A SQUID device with two junctions in parallel. The bias current $I$ enters the device from the left and splits in $I_1$ and $I_2$. Both junctions have phase differences $\theta_1$ and $\theta_2$ across them. A screening current $J$ can be present in the junction. The magnetic field (denoted by the externally applied flux $\Phi_{\text{ext}}$ points out of the paper. \textbf{(b)} A ring-shaped junction array. Here, there are $N$ junctions in the horizontal and vertical direction that enclose a hole. The phase differences are now denoted by their side ($\theta_{\text{t}}$ for the top, $\theta_{\text{b}}$ for the bottom and $\theta_{\text{s}}$ for the side). \textbf{(c)} Multiple rings of junctions. The effective area with which the critical current oscillates is no longer related to the area spanned by $N^2$, but is rather given by $N_{\text{eff}}^2$, which lies in between the smallest and largest ring of junctions.}
	\label{figS_effhole}
\end{figure}
In our experimental ring-shaped JJA devices, the main oscillations that arise from vortices entering the central hole scale do not perfectly scale with the hole size as we predicted in the previous section. In our previous work~\cite{SI_ownwork} we constructed a prefactor to explain the oscillations, but here we seek to find an expression for this correction. We do so by speaking of an \emph{effective area} which is represented by the hole size times some correction factor. In this section we derive this correction factor. We start our reasoning for a SQUID, then move on to a single ring of junctions and then consider multiple rings.

\subsection{SQUID devices}
For a SQUID, the device contains two junctions that each follow the Josephson equation, i.e.
\begin{align}
    I_1&=I_c\sin\theta_1 \nonumber \\
    I_2&=I_c\sin\theta_2
    \label{eqn_SI_SQUIDIc}
\end{align}
A schematic overview of the currents and phases is presented in Fig.~\ref{figS_effhole}(a). Kirchhoff's current rule reads
\begin{equation}
    I=I_1+I_2
    \label{eqn_SI_Kirch}
\end{equation}
The total flux through the device is given by the external magnetic field and the induced field due to screening;
\begin{equation}
    \Phi=\Phi_{\text{ext}}+\Phi_{\text{ind}}=f\Phi_0+L(I_2-I_1)
\end{equation}
where $f=\Phi_{\text{ext}}/\Phi_0$. Lastly, the flux through a SQUID is quantized, so the phase winding should be quantized as well;
\begin{equation}
    \theta_2 - \theta_1 = 2\pi\left(n-\frac{\Phi}{\Phi_0}\right)
\end{equation}
We can now combine the equations for the flux and phase winding to obtain
\begin{equation}
    \theta_2-\theta_1 = 2\pi\left(n-\frac{1}{\Phi_0}\left[f\Phi_0 + L(I_2-I_1)\right]\right)
\end{equation}
By introducing a dimensionless parameter to represent the screening, $\beta_{\text{L}}=2\pi LI_c/\Phi_0$, we get
\begin{equation}
    \theta_2-\theta_1=2\pi(n - f) - \beta_{\text{L}}(\sin\theta_2 - \sin\theta_1)
\end{equation}
If we consider the simplest case, i.e. no screening, we get
\begin{equation}
    \theta_2 = \theta_1 + 2\pi(n-f)
\end{equation}
Plugging this into Eqn.~\ref{eqn_SI_Kirch} yields ($n$ = 0)
\begin{align}
    \frac{I}{I_c} &= \sin\theta_1 + \sin\theta_2 \nonumber \\
    &= \sin\theta_1 + \sin(\theta_1 - 2\pi f) \nonumber \\
    &= 2\sin(\theta_1-\pi f)\cos(\pi f)
\end{align}
This current is maximal when $\sin(\ldots)=1$, so
\begin{equation}
    I_{\text{max}} = 2I_c\left|\cos(\pi f)\right|
\end{equation}
This equation is periodic and has a period of $f$. 

\subsection{Ring of Josephson junctions}
We now consider a ring of Josephson junctions. We again start with the dc Josephson equation, which for each junction along a specific side (bottom, top or side; see Fig.~\ref{figS_effhole}(b)) yields
\begin{align}
    I+J&=I_c\sin\theta_{\text{b}} \nonumber \\
    I-J&=I_c\sin\theta_{\text{t}} \nonumber \\
    J&=I_c\sin\theta_{\text{s}} \\
    \label{eq_RJJA_dcJ}
\end{align}
The magnetic flux through the ring is given by
\begin{equation}
    \Phi=\Phi_{\text{ext}} + \Phi_{\text{ind}} = N^2f\Phi_0+LJ
\end{equation}
where $N$ denotes the number of junctions in the sides of the array. The phase winding in the ring is given by
\begin{equation}
    N(\theta_{\text{b}} - \theta_{\text{t}} + 2\theta_{\text{s}})=2\pi(n-N^2f)-\beta_{\text{L}}\left(\frac{J}{I_c}\right)
    \label{eq_RJJA_pha}
\end{equation}
Again, we consider no screening and ask ourselves the question when we get a maximum current through the array. The phase winding reduces to
\begin{equation}
    N(\theta_{\text{b}} - \theta_{\text{t}} + 2\theta_{\text{s}})=2\pi(n-N^2f)
\end{equation}
Since we have no screening, $J$ is zero, and as a consequence $\theta_{\text{s}}$ must be zero too. Then, to get the maximum current, we note that $\max(\sin\theta_{\text{t,b}})$ occurs for $\theta_{\text{t,b}}=\pi/2$, and thus
\begin{equation}
    2\pi\left(n-N^2f\right)=0
\end{equation}
The part in between brackets should be an integer to ensure that the flux through the SQUID is quantized, which happens for $f=N^{-2}\cdot\mathbb{N}$. Hence, the period of this ring is $f/N^2$.

\subsection{Multiple rings of Josephson junctions}
Before we consider a system with multiple rings, we consider the phase winding for cases for which $\beta_{\text{L}}>0$. The phase winding of Eqn.~\ref{eq_RJJA_pha} remains valid. Again, we are interested in finding the periodicity of the oscillations and thus seek when the array gives a maximal critical current. As the search is mostly around $f=0$, we note that for large arrays the sides will have a small $\theta_{\text{s}}$ and then $J\approx\theta_{\text{s}}$.\\ \\
To maximize the critical current, we note that the current on the bottom side adds up since the bias current and screening current run in the same direction. Hence, we solve our system for $I_{\text{max}}+J=I_c$. Given that $I+J=\sin\theta_{\text{b}}$, maximizing this equation gives $\theta_{\text{b}}=\pi/2$. We then seek to approximate $\theta_{\text{t}}$ and note that for a maximum current $\left|\theta_{\text{t}}-\pi/2\right|\ll1$. We then rewrite $\sin\theta_{\text{t}}=\cos(\theta_{\text{t}}-\pi/2)$ and use the small angle approximation to get
\begin{equation}
    \sin\theta_{\text{t}}\approx1-\left(\theta_{\text{t}}-\frac{\pi}{2}\right)^2
\end{equation}
By plugging this into Eqn.~\ref{eq_RJJA_dcJ} we get
\begin{align}
    &\begin{rcases}
    I_{\text{max}} - J &= I_c\left[1-\left(\theta_{\text{t}}-\frac{\pi}{2}\right)^2\right] \\
    I_{\text{max}} + J &= I_c 
\end{rcases}
I_c-2J \approx I_c\left[1-\left(\theta_{\text{t}}-\frac{\pi}{2}\right)^2\right] \\
\end{align}
And hence
\begin{equation}
    \frac{4J}{I_c}\approx\left(\theta_{\text{t}}-\frac{\pi}{2}\right)^2
\end{equation}
Solving this equation for $\theta_{\text{t}}$ yields two solutions, 
\begin{equation}
    \theta_{\text{t}}=\frac{\pi}{2}\pm2\sqrt{\frac{J}{I_c}}
\end{equation}
Since $\theta_{\text{t}} < \theta_{\text{b}}$, we only use
\begin{equation}
    \theta_{\text{t}}=\frac{\pi}{2}-2\sqrt{\frac{J}{I_c}}
\end{equation}
Now, given Eqn.~\ref{eq_RJJA_pha}, we get
\begin{align}
    2\pi(n-N^2f)-\beta_{\text{L}}\left(\frac{J}{I_c}\right)&= N\left(\frac{\pi}{2} - \left(\frac{\pi}{2}-2\sqrt{\frac{\pi}{2}}\right)+\frac{2J }{I_c}\right) \nonumber \\
    &= 2N\left(\sqrt{\frac{J}{I_c}}+\frac{J}{I_c}\right)
\end{align}
As we solve for $I_{\text{max}}+J=I_c$, we have $I_{\text{max}}/I_c=1-J/I_c$, and hence we solve our equation for $J/I_c$.
\begin{align}
    2N\left(\sqrt{\frac{J}{I_c}} + \frac{J}{I_c}\right) &= 2\pi(n-N^2f)-\beta_{\text{L}}\left(\frac{J}{I_c}\right) \nonumber \\
    \sqrt{\frac{J}{I_c}}+\frac{J}{I_c} &= \frac{\pi\left(n-N^2f\right)^2}{N}-\frac{\beta_{\text{L}}}{2N}\frac{J}{I_c} \nonumber \\
    \sqrt{\frac{J}{I_c}}+\left(1+\frac{\beta_{\text{L}}}{2N}\right)\frac{J}{I_c} &= \frac{\pi\left(n-N^2f\right)^2}{N}
\end{align}
Let $s=\frac{\pi(n-N^2f)^2}{N}$, $q=1+\frac{\beta_{\text{L}}}{2N}$ and $x=\frac{J}{I_c}$. Then we have to solve
\begin{equation}
    \sqrt{x}+qx=s
\end{equation}
which has solutions (we choose one)
\begin{align}
    x &= \frac{2qs\pm\sqrt{4qs+1}+1}{2q^2} \nonumber \\
    \rightarrow x &= \frac{1}{2q^2} + \frac{s}{q} - \frac{1}{q^2}\sqrt{\frac{1}{4}+qs}
\end{align}
Since $I_{\text{max}}/I_c=1-J/I_c$, we get
\begin{equation}
    \frac{I_{\text{max}}}{I_c}=1-\frac{1}{2q^2} - \frac{s}{q} + \frac{1}{q^2}\sqrt{\frac{1}{4}+qs}
\end{equation}
For small $s$, we can Taylor expand $\sqrt{\frac{1}{4}+qs}\approx\frac{1}{2}+qs-q^2s^2$ and hence
\begin{align}
    \frac{I_{\text{max}}}{I_c}&\approx1-s^2 \nonumber \\
    &\approx 1-\frac{\pi^2\left(n-N^2f\right)^2}{N^2}
\end{align}
This equation now gives the maximum current for a single ring. If we consider multiple rings (i.e. two rings), the currents of each ring add up,
\begin{align}
    \frac{I_{\text{max}}}{I_c} &= I_c\left(I_{\text{max}}^{N_1} + I_{\text{max}}^{N_2}\right) \nonumber \\
   &= 1 - \pi^2\left[\left(\frac{n-N_1^2f}{N_1}\right)^2 + \left(\frac{n-N_2^2f}{N_2}\right)^2\right]
\end{align}
We want to find where this equation maximizes $I_{\text{max}}$ for a given $f$. We thus seek to minimize the term within brackets. Hence, we compute
\begin{align}
    \frac{d}{dn}\left[\left(\frac{n-N_1^2f}{N_1}\right)^2 + \left(\frac{n-N_2^2f}{N_1}\right)^2\right] &= 0 \nonumber \\
    \frac{d}{dn}\left[\frac{n^2-2nN_1^2f-N_1^4f^2}{N_1^2}+\frac{n^2-2nN_2^2f-N_2^4f^2}{N_1^2}\right] &= 0 \nonumber \\
    \frac{2n}{N_1^2}-2f+\frac{2n}{N_2^2}-2f &= 0 \nonumber \\
    n\left(\frac{1}{N_1^2} + \frac{1}{N_2^2}\right) &= 2f \nonumber \\
    n &= 2\left(\frac{1}{N_1^2} + \frac{1}{N_2^2}\right)^{-1}f
\end{align}
Finally, for an arbitrary number of rings we can generalize this to
\begin{equation}
    n=R\left(\frac{1}{N_1^2} + \frac{1}{N_2^2} + \cdots + \frac{1}{N_R^2}\right)^{-1}f
\end{equation}
The original oscillation period of a single ring was given by $f/N^2$, reflecting an area of $N^2$, is now modified to an \emph{effective} hole size, whose side is given by
\begin{equation}
    N_{\text{eff}}=\left[\frac{1}{R}\left(\frac{1}{N_1^2} + \frac{1}{N_2^2} + \cdots + \frac{1}{N_R^2}\right)\right]^{-1/2}
\end{equation}
This effective side length for the hole will lie in between $N_1$ and $N_R$. A schematic figure of the situation is depicted in Fig.~\ref{figS_effhole}(c).

\newpage
\section{Flux focusing effects}
\begin{figure}[t!]
	\centering
	\includegraphics[width=0.8\textwidth]{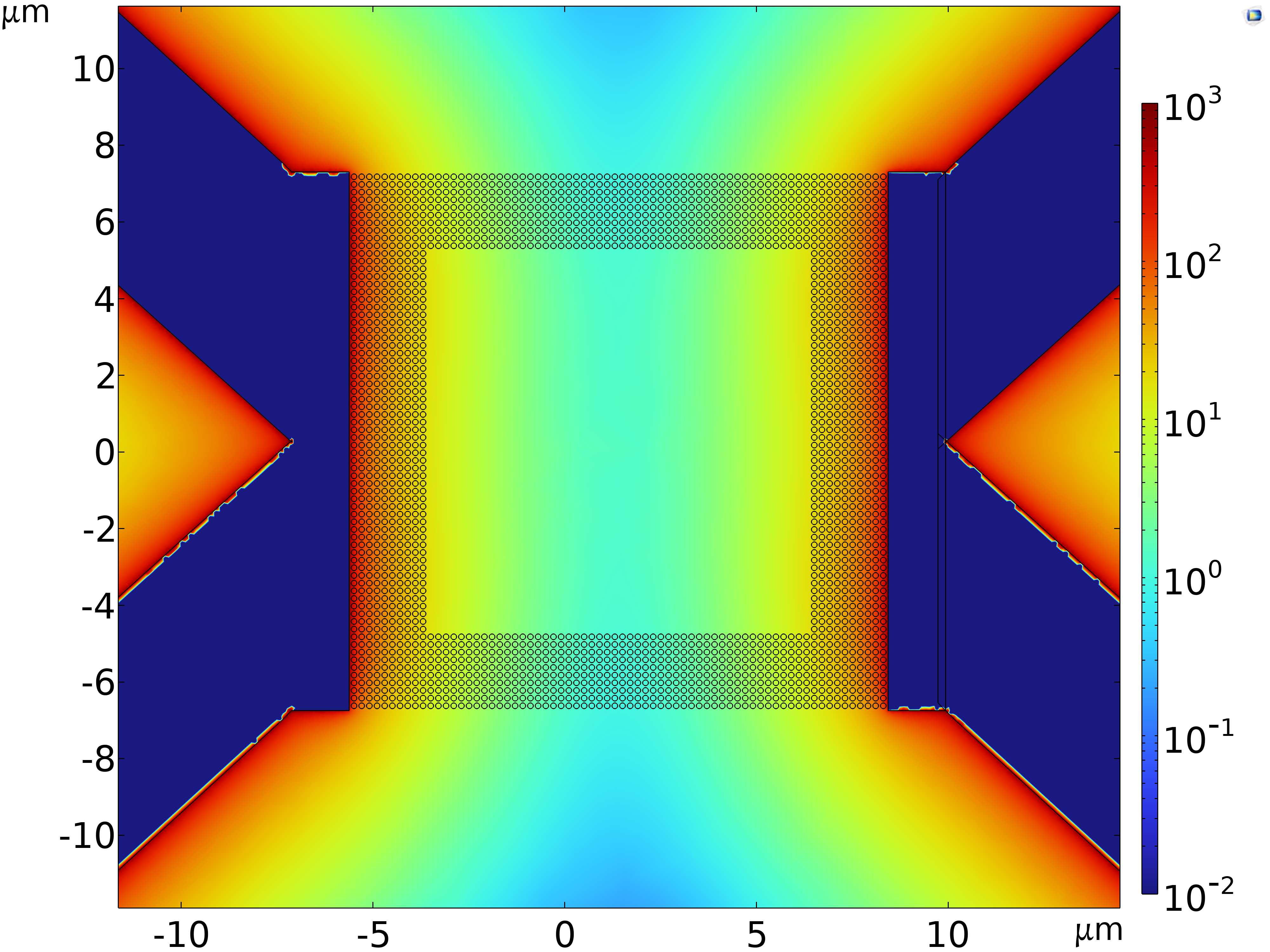}
	\caption{Flux focusing in the device. The map shows a 2D plane cut at the surface of the thin film. The value of the colormap represents how much the local magnetic field deviates from the applied magnetic field as a percentage, as defined by $100\%\cdot\frac{B-B_{\text{ext}}}{B_{\text{ext}}}$. }
	\label{figS_JJAmagins}
\end{figure}
\subsection{Flux focusing for $A_{\text{hole}}$, but not for $A_{\text{plaquette}}$}
In the main text we discuss how flux focusing is taken into account for the computation of the oscillation period due to the hole in the array, but we do not (need to) take it into account when we discuss the resonances that arise from the plaquette physics. Here we wish to discuss why the flux focusing is important in the former, but can be ignored for the latter case. \\ \\
We set up a simple COMSOL Multiphysics model to study how the magnetic field is influenced by the superconducting features on the sample. We use the magnetic fields, no currents (mfnc) physics package. We do not only simulate the islands themselves, but also the current leads close to the array, as we expect that these leads contribute most to the flux focusing. Next, we introduce Meissner screening in a very simplistic way: we make the superconductor behave as a magnetic insulator, which in COMSOL means that $\mathbf{n}\cdot\mathbf{B}=0$. We apply this condition to the current leads to enforce that the field within them is zero (i.e. perfect Meissner screening), but we choose not to enforce this condition on the small islands themselves. Rather, we leave the islands unchanged, as if they were not superconducting. While this may sound counterintuitive, the reason is actually quite simply. Firstly, radius of the islands is very comparable to the London penetration depth and hence most of the material is expected not to participate in screening. The second reason, more empirically, is simply that \emph{if} the islands \emph{would} screen, the field inside a plaquette would be higher and hence flux focusing would be required for the plaquette physics, but we know from literature~\cite{SI_Poccia, SI_Vervoort, SI_PhDLankhorst} and our own data that this is not needed. \\ 
We then apply a homogeneous external magnetic field and simulate how the magnetic field is screened from the leads and obtain the map as shown in Fig.~\ref{figS_JJAmagins}. The color represents how much the magnetic field deviates from the applied background field in percents. As expected, the screening leads to a most excessive magnetic field close to the edges of the leads, where the excess field strength decreases when moving further away from the leads. It is clear from the figure that a significant portion of this excess field enters the central hole, and as such this area receives more magnetic flux and thus requires the standard flux focusing correction (described in more detail below) to correct for this extra effective area. \\ 
We also observe how the same excess field penetrates part of the plaquettes, but we do note that the middle part of the array remains largely unaffected by the screening (i.e. the excess is less than 1\% for the middle of the array). For plaquette physics to happen, we simulate and consider that all plaquettes experience the same amount of external flux, but here we see that the islands close to the current leads fail in that regards. Hence, it is likely that no stable vortex configuration exists for these islands and that the plaquette physics only holds for the central part of the array for which the excess field is small. And thus, since the excess field is small in that region, no flux focusing is required to describe the area corresponding to the resonance features where $I_{\text{c}}$ spikes when $f=p/q$.

\subsection{Flux focusing area calculation for $A_{\text{hole}}$}
\begin{figure}[t!]
	\centering
	\includegraphics[width=0.8\textwidth]{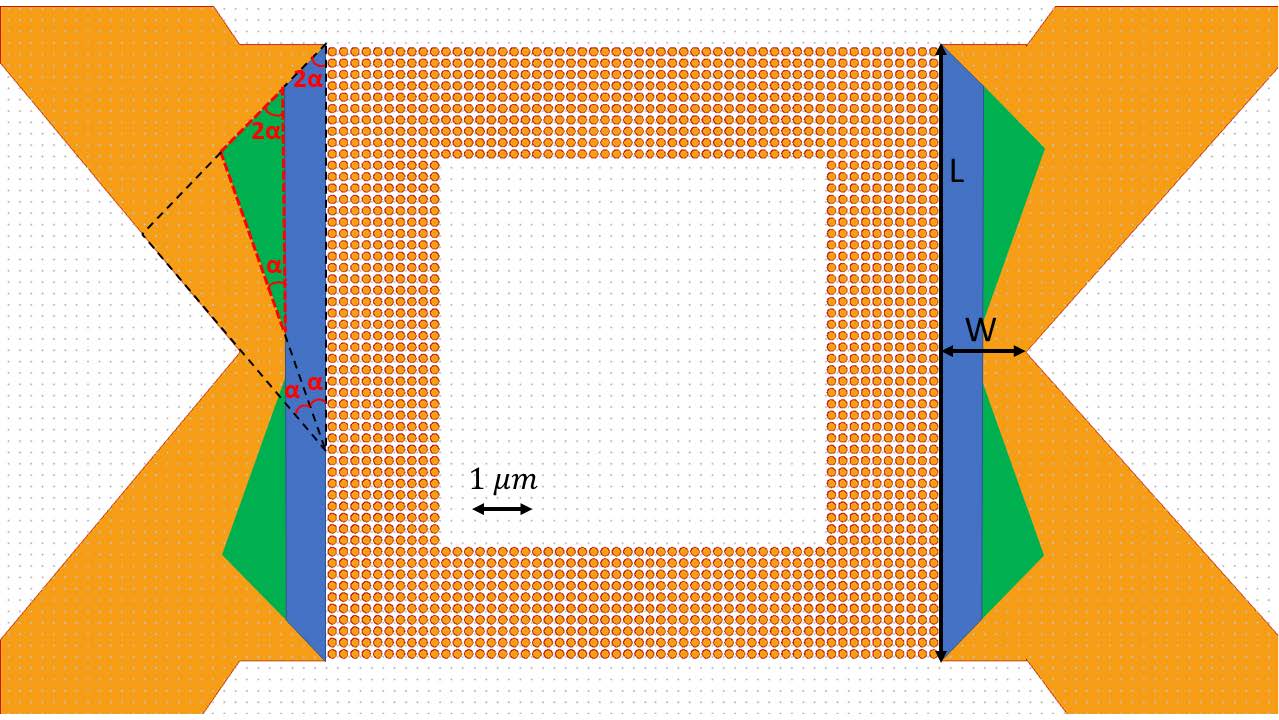}
	\caption{Flux focusing geometry. The magnetic flux lines that impinge on the blue and green regions will be forced to pass through the array and hence need to be included in the area of the device.}
	\label{figS_Aff}
\end{figure}
To compute the flux focusing effects that arise from the current leads we consider the geometry as shown in Fig.~\ref{figS_Aff}. To compute $A_{\text{ff}}$ we need to find the area of the blue and green regions. \\ 
The blue region is simply a rectangle with two triangles subtracted, and hence its area is
\begin{equation}
    A_{\text{blue}} = \frac{LW}{2}-\frac{W^2}{4}
\end{equation}
The area of the green triangle is the one that needs to be estimated. If one takes the base of the triangle to be roughly $L_{\text{base}}\approx\frac{1}{2}\left(L-W\right)$, then
\begin{equation}
    A_{\text{green}} \approx \frac{1}{8}\left(L-W\right)^2\cdot\frac{\tan(\alpha)}{1+\frac{\tan(\alpha)}{\tan(2\alpha)}}
\end{equation}
The total area is given by $A_{\text{ff}}=2A_{\text{blue}}+4A_{\text{green}}$ and hence
\begin{equation}
    A_{\text{ff}}=LW-\frac{W^2}{2}+\frac{1}{2}\left(L-W\right)^2\cdot\frac{\tan(\alpha)}{1+\frac{\tan(\alpha)}{\tan(2\alpha)}}
\end{equation}

\newpage
\section{SEM images}
\begin{figure}[t!]
	\centering
	\includegraphics[width=\textwidth]{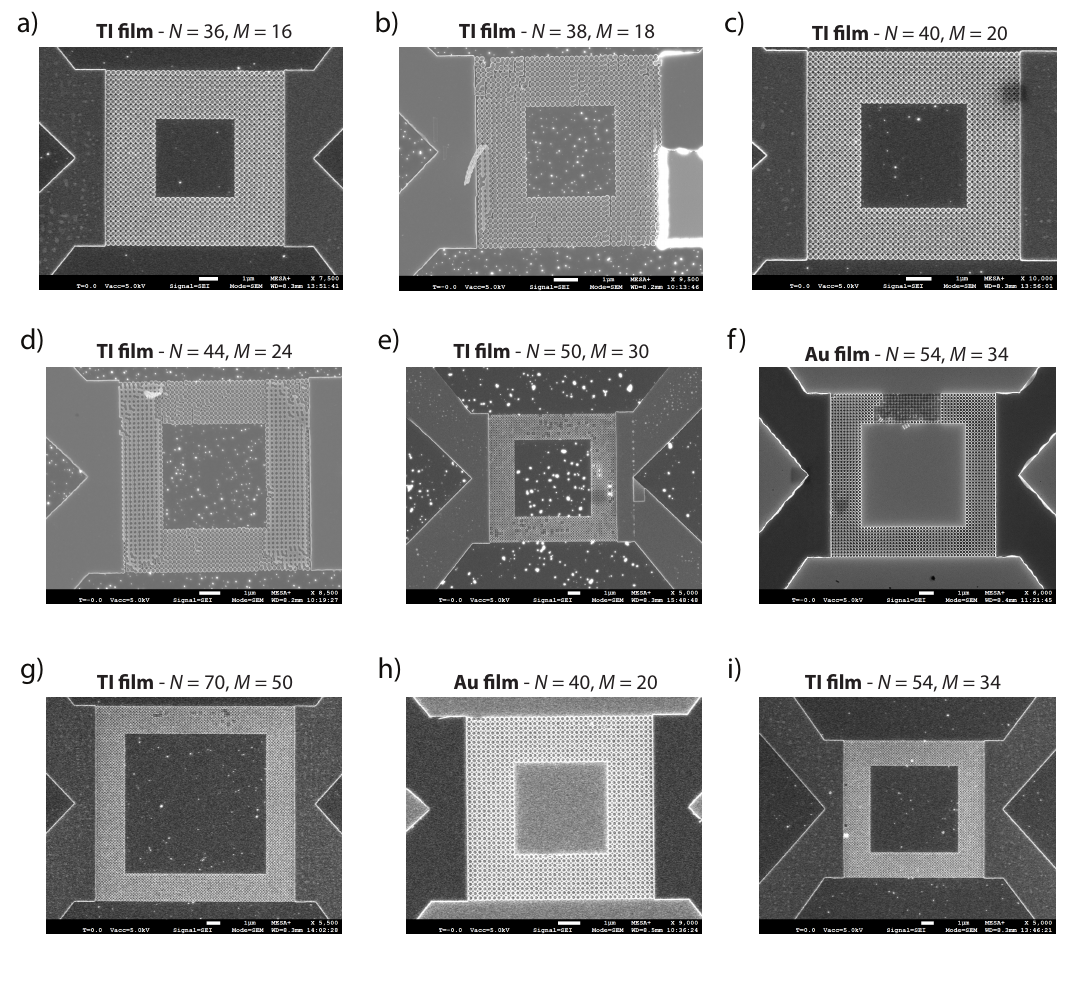}
	\caption{\textbf{SEM images of the devices used in this work.} Panels~(a) through~(g) correspond to the data shown in supplementary materials; Panel~(h) corresponds to the Au device of the main text and panel~(i) corresponds to the TI film of the main text. The title of each panel denotes the array sizes in terms of $N$ and $M$ and the underlying thin film on which the array is patterned.}
	\label{figS_SEM}
\end{figure}
Here we show SEM images of our devices. While most of the arrays are structurally intact (apart from lift-off sidewalls breaking off of some islands), there are devices (most notably panels b and d) where the array is severely disordered due to partially unsuccessful lift-off. 

\newpage
\section{Low-field data}
\begin{figure}[t!]
	\centering
	\includegraphics[width=\textwidth]{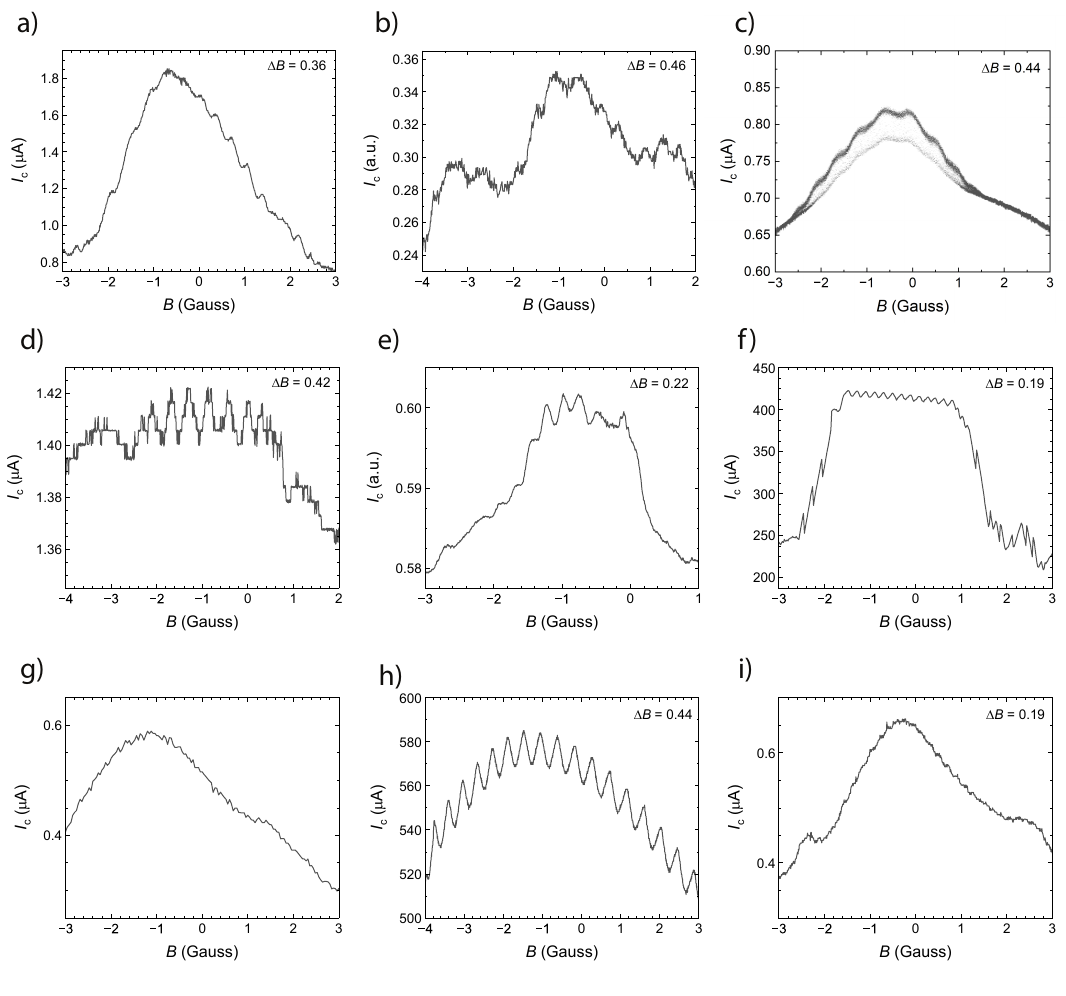}
	\caption{\textbf{Data for the low-field regime.} The labeling of the panels is consistent with Fig.~\ref{figS_SEM}. The textual inset shows the extracted oscillation period, with the exception of panel~(g) where no oscillations were present in the device. All panels were measured with averaged oscilloscope traces except for panel~(c) where a histogram recording shows the distribution of $I_c$ per magnetic field.}	
    \label{figS_small}
\end{figure}
Here we plot the low-field regime for each of the devices. The extracted oscillation periods are shown in the top-right corner of the figure, and they are plotted as data points in the main text's figure.

\newpage
\section{Intermediate-field data}
\begin{figure}[t!]
	\centering
	\includegraphics[width=\textwidth]{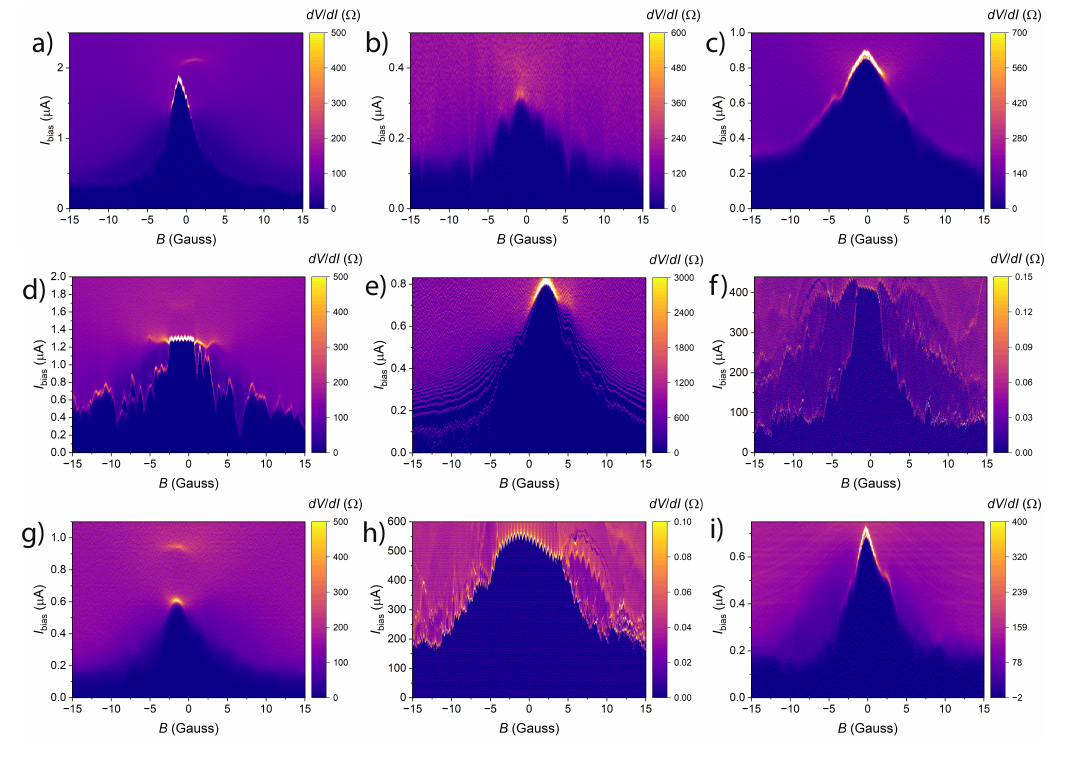}
	\caption{\textbf{Data for the intermediate regime.} The labeling of the panels is consistent with Fig.~\ref{figS_SEM}.}
	\label{figS_interfits}
\end{figure}
Here we plot the intermediate field regime for each of the devices. For each device, the differential resistance is computed by performing numerical differentiation. Afterwards, a smoothing operation with a very small window of 5 points was applied in the current direction to decrease the noise on the maps.  

\newpage
\section{Geometric inductance of a plaquette}
\label{SI_geom}
\begin{figure}[t!]
	\centering
	\includegraphics[width=0.6\textwidth]{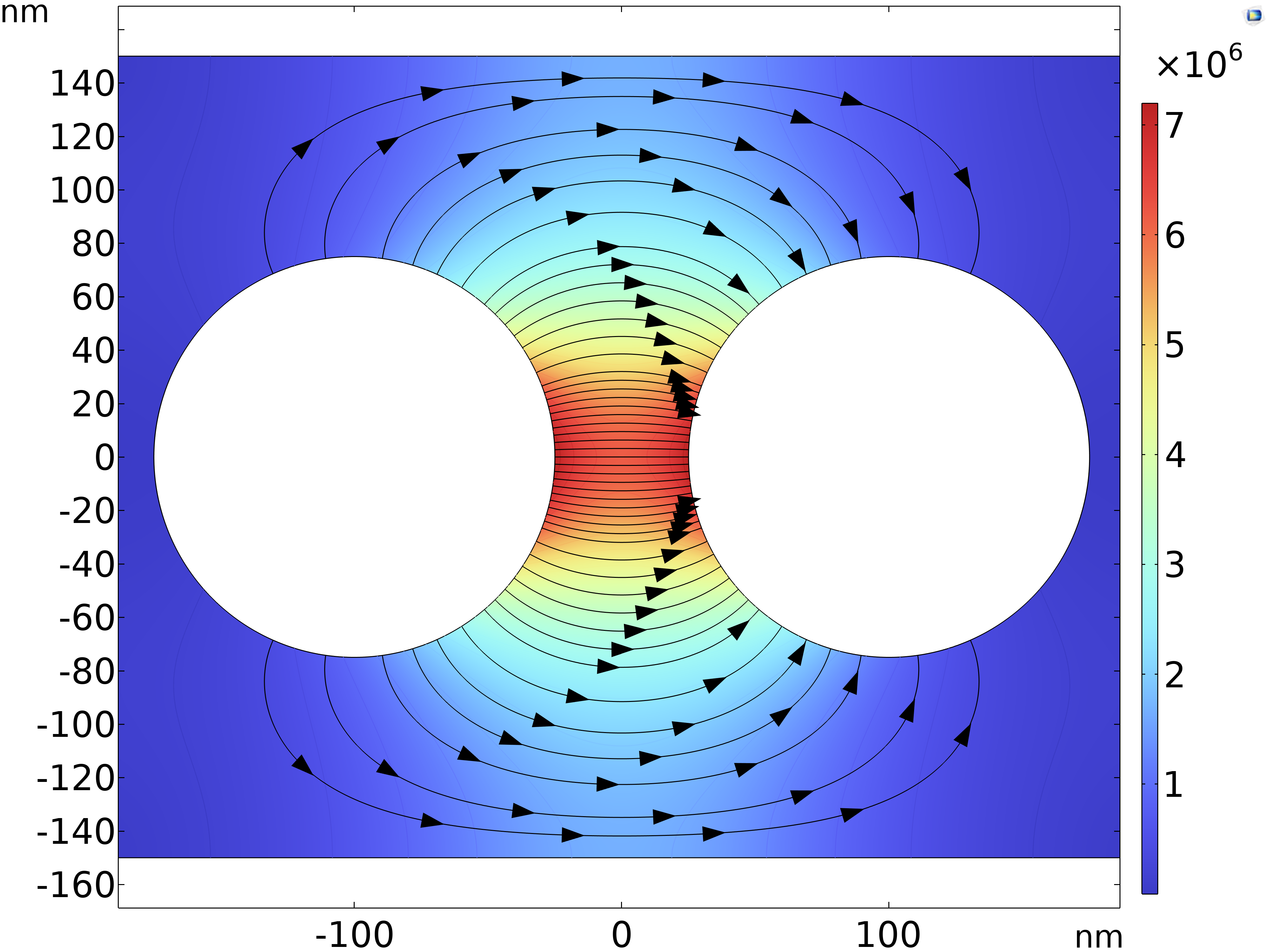}
	\caption{Current density distribution (in A/m$^2$) in between two islands when considering a non-superconducting system. One island is set as a source of 1~A, the other island is the sink. The simulation was performed in COMSOL Multiphysics and was set up in a similar fashion to the simulation in the main text.}
	\label{figS_COMSOL}
\end{figure}
In the main text we write that the geometric inductance of a plaquette is about 2~pH. Here we give details about this estimation. \\ \\
To estimate the inductance of a plaquette we use the geometric inductance for a wire loop with a given loop radius $r$ and wire radius $s$, given by \cite{SI_Shea}
\begin{equation}
    L_{\text{geom}}=2\pi r\mu_0\ln{\left(\frac{r}{s}\right)}
\end{equation}
where $\mu_0$ is the vacuum magnetic permeability. For our arrays, $r=a/\sqrt{2}$ with $a$ being the lattice constant. The radius of the wire depends on how the current distributes itself in between the circular islands; most of the current will flow near the center of the islands as the distance is the shortest there, as is seen in Fig.~\ref{figS_COMSOL}. Considering that the superconducting islands are coupled by the proximity effect, the dependence on distance will only be more extreme. If we take a conservative value for $s=1/3\text{ } \times\text{ island radius}$, we find $L_{\text{geom}}=1.9$~pH.

\newpage
\section{Kink in envelope shape of $I_c(f)$}
\begin{figure}[t!]
	\centering
	\includegraphics[width=\textwidth]{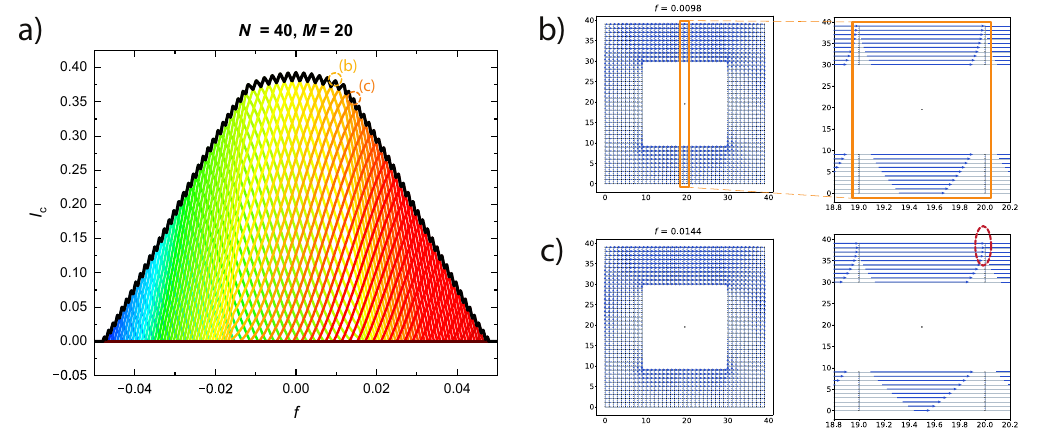}
	\caption{\textbf{Kink in the envelope of $I_c(f)$.} \textbf{(a)} The $I_c(f)$ pattern for a $N=40$, $M=20$ array. Each colored line represents a different value for $n_{\text{hole}}$, and the black line represents the envelope (max value of all curves). At $f\approx0.012$ a kink is visible in the envelope curve. The colored labels denote the location ($f$, $I_c$ where the data of the respective panels have been extracted). \textbf{(b)} Visual representation of the currents within the array at the value where $I_c$ is the highest for $n_{\text{hole}}=5$ ($f<f_{\text{kink}}$). The length of the arrow represents the magnitude of the current flow between two islands. The left panel shows the full array, the right panel shows a zoom of the array, as indicated by the orange boxes. \textbf{(c)} Same figures as for panel (b), but now for $n_{\text{hole}}=8$ such that $f>f_{\text{kink}}$.}
	\label{figS_kink}
\end{figure}
For larger arrays (i.e. with sizes of our fabricated devices) it is impossible to perform simulations for all vortex configurations as performed in Sec~III of the main text. In Fig.~\ref{figS_kink}(a) we show the $I_c(f)$ pattern for a typical experimental array, where $N=40$ and $M=20$. We observe a kink in the envelope (black line) at $f\approx0.012$. To understand the origin of this kink we plot the current distribution through the array at two different locations of ($f$, $I_c$), where one location has $f<f_{\text{kink}}$ and the other $f>f_{\text{kink}}$. The current distributions are marked by (b) and (c) in the panel and their current density distribution is shown in the respective panels. For each panel, the left figure shows the current distribution throughout the entire array, and the right panel is a zoom of the central part (indicated by the orange box). We observe that for $f<f_{\text{kink}}$ the current distribution is only limited by the $I_c$ of a single row of islands, while for $f>f_{\text{kink}}$ the circulating currents due to the vortices in the hole are so large that multiple rows are at their maximum current. This is indicated by the red circle in the right figure of panel (c).

\newpage
\section{The effect of finite inductance}
\begin{figure}[t!]
	\centering
	\includegraphics[width=\textwidth]{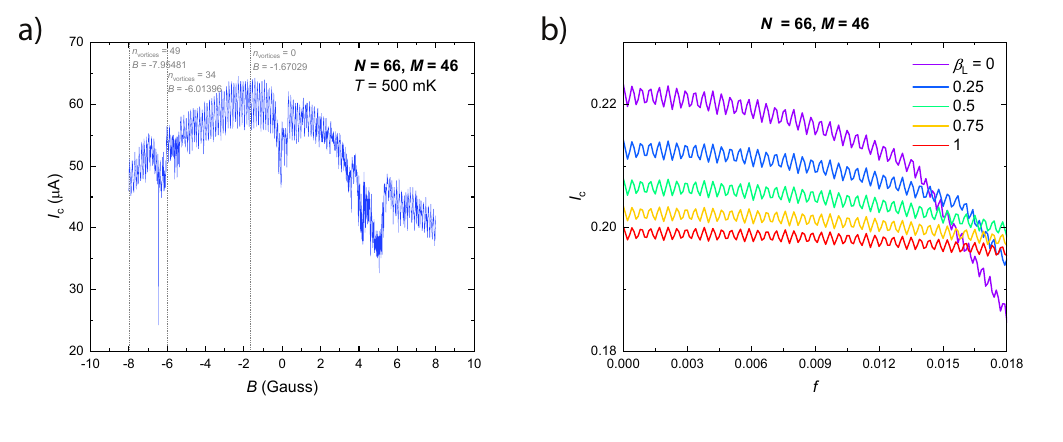}
	\caption{\textbf{Influence of $\beta_{\text{L}}$}. \textbf{(a)} Experimental $I_c(B)$ curve measured on a $N=66$, $M=46$ array of Nb islands on top of a thin film of Au. The data shows many oscillations. \textbf{(b)} Based on the simulations (usually evaluated for $\beta_{\text{L}}=0$) a kink should appear after $n_{\text{hole}}=33$, but the experimental data does not show such clear kink. By changing the value of $\beta_{\text{L}}$ we can show that this kink shifts to higher values of $n_{\text{hole}}$.}
	\label{figS_betaL}
\end{figure}
For one of our experimentally fabricated and measured devices ($N=66$, $M=46$) we measured many oscillations in $I_c(B)$, up to $n_{\text{hole}}=50$. The data is shown in Fig.~\ref{figS_betaL}(a). In simulations for these values of $N$ and $M$ we see that there is a kink in the envelope $I_c(f)$ as discussed in the preceeding section. Panel~(b) shows the simulated results, where the curve for $\beta_{\text{L}}=0$ shows this kink clearly at $n_{\text{hole}}=33$. However, the experimental data does not show such a kink. \\
We repeat the simulations for different values of $\beta_{\text{L}}$ and show that with increasing $\beta_{\text{L}}$ the kink shifts to higher values of $n_{\text{hole}}$ while the oscillation period is not affected and the modulation depth of the device hardly changes. A value of $\beta_L>1$ is also consistent with what we discussed in the main text and Sec.~\ref{SI_geom} of the appendix.